\documentclass[reprint,superscriptaddress,preprintnumbers,nofootinbib,
  amsmath,amssymb,aps,prl,floatfix]{revtex4-1}
\usepackage[utf8]{inputenc}
\usepackage{graphicx,hyperref}
\usepackage{cleveref}
\usepackage[labelfont=bf,labelsep=quad,justification=justified]{caption}
\hypersetup{pdftitle={N-jettiness soft functions at N3LO},
  pdfcreator={},colorlinks=true,
  linkcolor=[rgb]{0.15,0.35,0.75},citecolor=[rgb]{0.675,0,0.2},
  urlcolor=[rgb]{0.15,0.35,0.65}}
\newcommand{\Tau}{{\cal T}_N}
\newcommand{\HatTau}{\widehat{\cal T}_N}
\newcommand{\TauN}[1]{{\cal T}_{#1}}

\newcommand{\TauBar}{{\cal T}^{\rm inc.}_N}

\newcommand{\dd}{\mathrm d}
\newcommand{\CERNaff}{CERN, Theoretical Physics Department, CH-1211 Geneva 23, Switzerland}
\newcommand{\KITaff}{Institute for Theoretical Particle Physics, KIT, 76128 Karlsruhe, Germany}
\newcommand{\EDBaff}{Higgs Centre for Theoretical Physics, School of Physics and Astronomy,
The University of Edinburgh, Edinburgh EH9 3FD, Scotland, UK}
\newcommand{\UBernaff}{Albert Einstein Center for Fundamental Physics, Institut f\"ur Theoretische Physik, Universit\"at
Bern, Sidlerstrasse 5, CH-3012 Bern, Switzerland}

\usepackage{soul}

\begin{document}
\preprint{TTP26-049, P3H-26-106, CERN-TH-2026-339}
\title{$N$-jettiness soft functions at N$^3$LO: the dipole contributions}

\author{Luca Buonocore}\affiliation{\CERNaff}~\affiliation{\UBernaff}
\author{Maximilian Delto}\affiliation{\CERNaff}
\author{Kirill Melnikov}\affiliation{\KITaff}
\author{Pier Francesco Monni}\affiliation{\CERNaff}
\author{Andrey Pikelner}\affiliation{\EDBaff}
\author{Gherardo Vita}\affiliation{\CERNaff}
\begin{abstract}
Using a novel method proposed by us recently, we compute  the dipole component of the $N$-jettiness soft function at next-to-next-to-next-to-leading order (N$^3$LO) in perturbative QCD for an arbitrary number of hard emitters.
We provide high-precision, ready-to-use numerical grids for soft functions required to describe the $pp\to X+j$, $p p\to j j$, and $pp\to X + jj$ processes at leading color with N$^3$LO QCD accuracy using the $N$-jettiness slicing.
Our results open up the era of N$^3$LO QCD precision for multijet production at colliders.
\end{abstract}
\maketitle

\paragraph*{Introduction.---}
Jet production is central to the physics program of the Large Hadron
Collider (LHC)~\cite{ATLAS:2019mfr,CMS:2023fix,ATLAS:2023tgo,CMS:2024trs,CMS:2024hgc,ATLAS:2025lfx,ATLAS:2025okg,CMS:2026ecv,CMS:2025hfp} and will remain so in the coming years. 
Indeed, the high-luminosity LHC will extend the reach of experimental measurements and increase their sensitivity to subtle details of QCD dynamics. Exploiting new experimental opportunities requires predictions that resolve the measured jet kinematics and accommodate experimental selection cuts.
Given their ubiquitous role, advancing the theoretical understanding of jets at hadron colliders is critical for extracting the maximal amount of information from LHC data~\cite{Huss:2025nlt}.

Such  understanding is being constantly refined through the development of parton shower event generators~\cite{Campbell:2022qmc, vanBeekveld:2026uxl} and by pushing fixed-order predictions to higher perturbative orders~\cite{Boughezal:2015aha,Boughezal:2015dva,Boughezal:2015ded,Gehrmann-DeRidder:2015wbt,Gehrmann-DeRidder:2017mvr,Currie:2017eqf,Czakon:2021mjy,Alioli:2025hpa,Devoto:2026hdw}. 
In this context, reaching N$^3$LO accuracy for processes with final state jets is the current frontier and a major challenge for perturbative QCD~\cite{Caola:2022ayt}. This challenge, however, needs to be met to achieve the 
few-percent-precision goals of  high-luminosity LHC~\cite{Azzi:2019yne,ATLAS:2025eii}.
In fact, recent calculations of color-singlet production have demonstrated that N$^3$LO QCD
corrections can affect cross sections at the percent level and  even
beyond~\cite{Anastasiou:2016cez,Mistlberger:2018etf,Chen:2022cgv,Neumann:2022lft,Campbell:2023lcy,Gehrmann-DeRidder:2026edl}.

\begin{figure}[t]
\centering
\includegraphics[width=0.65\columnwidth,trim=334bp 89bp 383bp 66bp,clip]{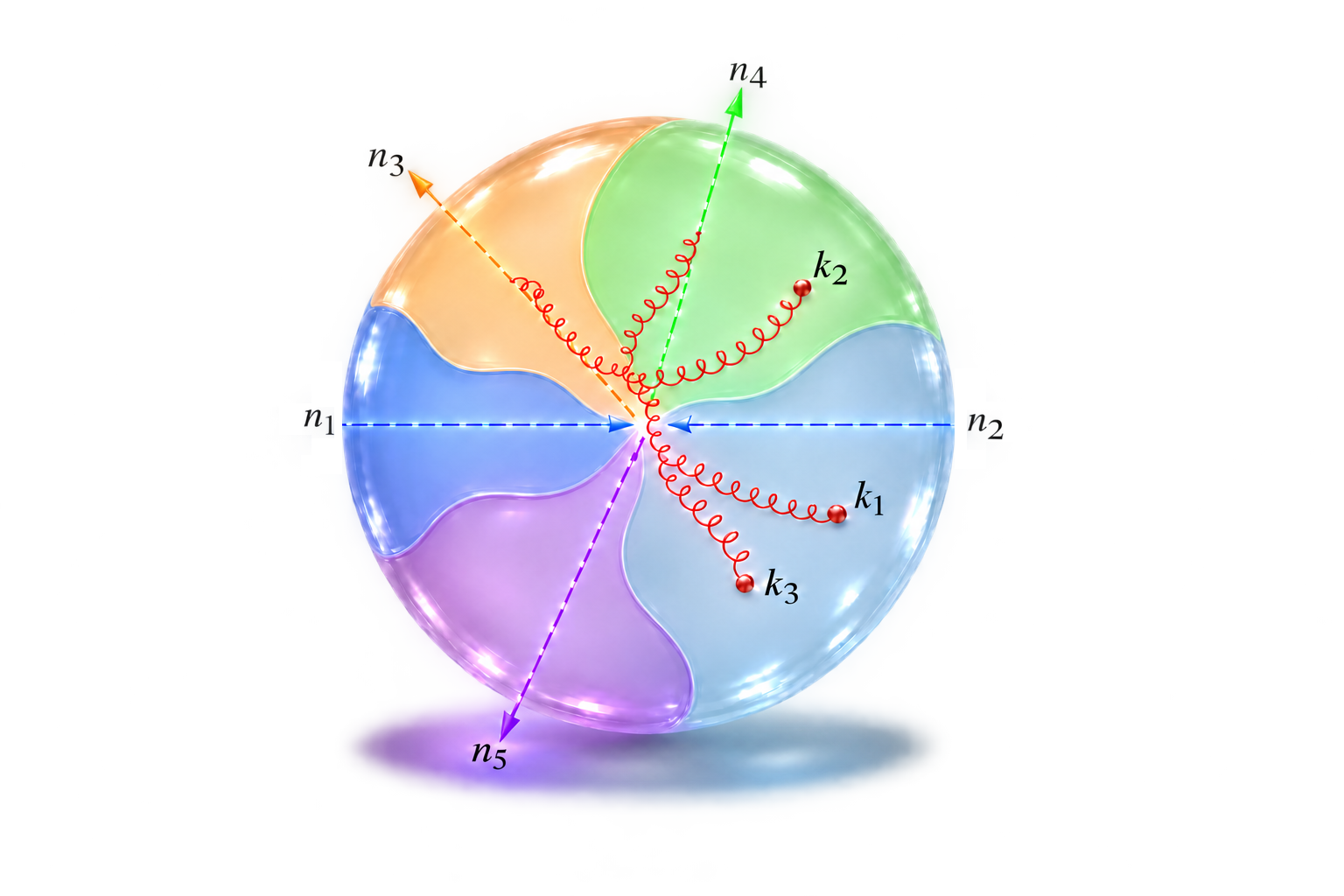}
\caption{Pictorial representation of a triple-real contribution to the
$3$-jettiness soft function.}
\label{fig:soft-radiation}
\end{figure}

For multijet production, $N$-jettiness slicing~\cite{Boughezal:2015dva,Gaunt:2015pea} provides a route to achieve this goal. For hadron collider processes, this event shape
measures radiation relative to two beams and $N$ jet
axes~\cite{Stewart:2010tn}, partitioning the final state into beam and jet regions, as illustrated in Fig.~\ref{fig:soft-radiation}.
As in other slicing methods~\cite{Catani:2007vq}, a small resolution
cut separates two kinematic regimes. Above the cut, an N$^3$LO QCD calculation  reduces to an NNLO one with an  additional resolved parton.

Below the cut, the N$^3$LO correction follows from a factorization theorem in SCET~\cite{Bauer:2000yr,Bauer:2001yt}, that reads, at leading color~\cite{Stewart:2010tn,Jouttenus:2011wh}, 
\begingroup
\small
\medmuskip=2mu
\thickmuskip=3mu
\begin{equation}\label{eq:factorization}
 \frac{\dd\sigma_{\rm LP}}{\dd\Phi_N\,\dd\Tau}
 =\sum_{\kappa}\operatorname{Tr}\!\left[
   \boldsymbol H_{\kappa}\,
   \boldsymbol{\mathcal S}^{(R)}_{\Tau,\kappa}\right]
   \otimes B_{\kappa_1}\otimes B_{\kappa_2}
   \otimes\bigotimes_{i=3}^{N+2}J_{\kappa_i}.
\end{equation}
\endgroup

In the above equation, jet ($J_{\kappa_i}$) and beam ($B_{\kappa_i}$) functions describe radiation collinear to the jets and the beam, respectively;
they are already known through three loops~\cite{quarkjet3loop,gluonjet3loop,Ebert:2020unb,Baranowski:2022vcn}. 
The hard function matrix ($\boldsymbol H_{\kappa}$) describes hard, virtual corrections to  a particular  scattering process. For
$pp\to V+j$ production
and $pp\to H+j$ production in the heavy-top limit, it is also known through three loops~\cite{Gehrmann:2023jyv,Vjet3loop,Chen:2025utl,Hjet3loop}.  
The soft function matrix $\boldsymbol{\mathcal S}^{(R)}_{\Tau,\kappa}$, describing the soft wide-angle radiation, is therefore the \emph{only} unknown ingredient for
applying $N$-jettiness slicing to the computation of N$^3$LO QCD corrections to these processes.

In this Letter we determine the complete dipole contribution to the $N$-jettiness soft function at N$^3$LO QCD for an arbitrary number of hard directions. 
This contains the leading-color contribution to the full $N$-jettiness soft function and, hence, completes the calculation of Eq.~\eqref{eq:factorization} at the third perturbative order in leading-color QCD.
We present results for $1$-jettiness, $2$-jettiness for both the production of two back-to-back jets as well as for their associated production with a color singlet, and for $3$-jettiness for selected jet kinematics. 

\paragraph*{The soft function.---} The multijet soft function encodes correlations in soft radiation emitted by the hard partons and is defined by the bare Wilson-line matrix element~\cite{Jouttenus:2011wh,Buonocore:2026yai}
\begin{equation}\label{eq:soft-definition}
 \begin{aligned}
 \boldsymbol{\mathcal S}_{\Tau}(\tau)
 =\langle0|&T\{\boldsymbol Y_{n_1}\cdots\boldsymbol Y_{n_{N+2}}\} \\&\times\delta(\tau-\HatTau)\,
 \bar T\{\boldsymbol Y_{n_{N+2}}^\dagger\cdots
             \boldsymbol Y_{n_1}^\dagger\}|0\rangle.
 \end{aligned}
\end{equation}
The operators $T$ and $\bar T$ impose time and anti-time ordering.
Each Wilson line follows the lightlike direction of a hard parton, in
its color representation, from past infinity to the interaction point
for an incoming parton and from that point to future infinity for an
outgoing parton. All four-vectors $n_i$ have unit time components.
The operator $\HatTau$ measures the jettiness observable on ensembles of soft partons in the final state. 
For soft momenta $k_a$, $N$-jettiness is 
computed as~\cite{Stewart:2010tn} 
\begin{equation}\label{eq:meas}
 \Tau=\sum_a\min_i(n_i\cdot k_a),
 \;\;\; i \in [1,\dots, N+2]\,.
\end{equation}

In Laplace space, with $u$ conjugate to $\tau$, non-Abelian
exponentiation organizes the logarithm of the soft matrix in terms of connected color structures~\cite{Gatheral:1983cz,Frenkel:1984pz,Gardi:2013ita,Buonocore:2026yai},
\begin{equation}\label{eq:lnS}
 \ln\widetilde{\boldsymbol{\mathcal S}}_{\Tau}(u)
 =\tilde{\boldsymbol s}^{\rm dip.}_{\Tau}(u)
 +\tilde{\boldsymbol s}^{\rm tri.}_{\Tau}(u)
 +\tilde{\boldsymbol s}^{\rm quad.}_{\Tau}(u)+\cdots 
\end{equation}
The dipole term $\tilde{\boldsymbol s}^{\rm dip.}_{\Tau}$ receives contributions starting at one loop and correlates, via the exchange of soft emissions, two hard partons $i$ and $j$ through the product of their color charges $\boldsymbol T_i\cdot\boldsymbol T_j$ (in the notation of Ref.~\cite{Catani:1996vz}).
Higher connected color correlations form a separate sector of the soft matrix~\cite{Catani:2019nqv,Dixon:2019lnw,Almelid:2015jia},
with tripole ($\tilde{\boldsymbol s}^{\rm tri.}_{\Tau}$) and quadrupole ($\tilde{\boldsymbol s}^{\rm quad.}_{\Tau}$)
color correlators first entering at two and three loops, respectively. 

The dipole contribution proportional to $\boldsymbol T_i\cdot\boldsymbol T_j$ is determined by  the matrix elements depending  only on two hard direction $n_i$, $n_j$. However, it acquires a dependence on every other light-like direction in the process through the $N$-jettiness measurement function in~Eq.~\eqref{eq:meas}.


The one-loop soft function~\cite{Jouttenus:2011wh} and NNLO results for one-~\cite{Boughezal:2015eha,Campbell:2017hsw} and
two-jettiness~\cite{Jin:2019dho} 
soft functions have been followed by NNLO calculations for arbitrary numbers of lightlike
directions~\cite{Bell:2023yso,Agarwal:2024gws,Buonocore:2026yai}.
At N$^3$LO, the $0$-jettiness soft function was first computed in 
Refs~\cite{Baranowski:2022khd,Chen:2022yre,Baranowski:2024ene,Baranowski:2024ysi,Baranowski:2024vxg}. This result was later confirmed in Ref.~\cite{Buonocore:2026tsu} (see also Ref.~\cite{Aglietti:2026ksi}) using a novel method which makes it possible to compute the dipole contribution to the soft function  for arbitrary number of hard directions.

\paragraph*{N$^3$LO soft functions made simple.---}
The central idea of the method proposed in  Refs.~\cite{Buonocore:2026yai,Bennett:2025jli,Buonocore:2026tsu,Buonocore:2026PSR} is that it is possible and, in fact, straightforward to separate the singular structure of the soft function from the detailed knowledge of how individual emissions populate the $N$-jettiness
regions~\cite{Buonocore:2026yai,Buonocore:2026tsu}.
For each of the connected color structures in~Eq.~\eqref{eq:lnS}, we compare the exact measurement function~in~Eq.~\eqref{eq:meas} with an inclusive one that assigns the total radiated momentum as follows
\begin{equation}\label{eq:measurement}
 \TauBar=\min_i\left(n_i\cdot\sum_a k_a\right).
\end{equation}

The construction is iterative. At a given  perturbative order $n$, assuming that  exact results for the soft function at all lower orders $k<n$ are known, we write the dipole term in Eq.~\eqref{eq:lnS} as a sum over ordered pairs of emitters (dipoles) as (in units of $\alpha^n_s/(4\pi)^n$)
\begin{equation}\label{eq:inclusive-delta}
 \begin{aligned}
 \tilde{\boldsymbol s}^{(n),\,\mathrm{dip.}}_{\Tau}
 &=\sum_{i\ne j}\boldsymbol T_i\cdot\boldsymbol T_j\,
       \tilde{s}^{(n)}_{\Tau,\,\{i,j\}},\\
 \tilde{s}^{(n)}_{\Tau,\,\{i,j\}}
 &=\tilde{s}^{(n)}_{\TauBar,\,\{i,j\}}
       +\Delta\tilde{s}^{(n)}_{\Tau,\,\{i,j\}}.
 \end{aligned}
\end{equation}
For each dipole $\{ij\}$, we separated the corresponding contribution to the soft function $\tilde{s}^{(n)}_{\Tau,\,\{i,j\}}$ into the sum of the inclusive
approximation, obtained by using the measurement in Eq.~\eqref{eq:measurement}, and a correction that accounts for non-inclusive effects in the actual soft function~\eqref{eq:lnS}.

The ultraviolet poles of a connected dipole contribution arise when all correlated
emissions become collinear to the same Wilson line~\cite{Buonocore:2026yai,Buonocore:2026tsu}.
In either collinear limit, the emissions lie in a single $N$-jettiness region, where the measurement is additive in the contribution of each emission, and therefore coincides with the inclusive counterpart.
The inclusive approximation therefore reproduces the full ultraviolet pole structure of the dipole contributions. Since $\TauBar$ depends only on the total radiated momentum, we
obtain $\tilde{s}^{(n)}_{\TauBar,\,\{i,j\}}$ by integrating the fully
differential soft function~\cite{Li:2011zp,Li:2016ctv,Duhr:2022cob,Moult:2022xzt}
over the total momentum with the Laplace weight $e^{-u\TauBar}$, retaining analytic control over the ultraviolet poles~\cite{Buonocore:2026yai,Buonocore:2026tsu}.

The correction term $\Delta\tilde{s}^{(n)}_{\Tau,\,\{i,j\}}$ arises from resolving radiation in distinct $N$-jettiness regions and modifies only the boundary term of the exponent~\eqref{eq:lnS}.
The key point of the decomposition in Eq.~\eqref{eq:inclusive-delta} is that this correction is a finite, kinematics-dependent boundary term in Laplace space. Therefore, its inverse transform
contributes only to the coefficient of $\delta(\tau)$ in momentum space.

The exact and inclusive measurements coincide for a single emission. As a consequence, their difference removes both the single-real double-virtual
contribution and the double-unresolved singularities of triple emission,
reducing the required subtraction for the three-loop $\Delta\tilde{s}^{(n)}_{\Tau,\,\{i,j\}}$ to that of an NLO
calculation~\cite{Buonocore:2026tsu}. For each dipole we combine the
squared tree-level triple-soft current~\cite{Catani:2019nqv,Catani:2022hkb,DelDuca:2022noh}
and the one-loop double-soft interference~\cite{Zhu:2020ftr,Catani:2021kcy,Czakon:2022dwk}
with the measurement difference 
\begin{equation}
    w_m(n_1,\dots,n_{N+2}; \{k_m\})=e^{-u\Tau}-e^{-u\TauBar},
\end{equation}
on $m=2,3$ emissions and write 
\begin{equation}\label{eq:local-subtraction}
 \Delta\tilde s^{(3)}
	=\int_{\Phi_3}\!\bigl({\cal M}_{s,3}^{(0)}w_3-{\cal C}\bigr)
	+\int_{\Phi_2}\!\bigl({\cal M}_{s,2}^{(1)}w_2+\int_{\rm rad}{\cal C}\bigr).
\end{equation}
The integral of the counterterm ${\cal C}$ over the unresolved emission
cancels the poles of the coupling-renormalized virtual contribution.
In Ref.~\cite{Buonocore:2026tsu} we introduced two distinct subtraction schemes. In the observable-based scheme, previously formulated in Ref.~\cite{Abreu:2026oxj}, we construct ${\cal C}$ by projecting the measurement onto two emissions
while retaining the full triple-soft matrix element. In the matrix-element-based scheme, we derive the counterterms from
the single-soft and pair-collinear limits of the triple-soft square currents.

\paragraph*{Validation of the computational setup.—}
The two subtraction schemes introduced above are used  in independent implementations of the method, providing a strong validation of the  computational setup and the results.
As a first check, we verify the cancellation of infrared singularities and the independence of the predictions of the technical cuts. We further check that both  implementations reproduce the known result for the $0$-jettiness soft function.

For $1$-jettiness, we evaluate the correction $\Delta\tilde{s}^{(n)}_{\TauN{1}}$ in both subtraction schemes, finding agreement for all dipoles and over the full range of jet rapidities considered. We have also verified that the three-loop dipole coefficients satisfy the expected symmetries under the exchange of the hard directions of the Wilson lines. 

Furthermore, additional strong checks can be obtained by considering  the behavior of the soft function in the forward limit in which the jet direction $n_3$ becomes collinear to either beams, by extending the two-loop analysis of Ref.~\cite{Bell:2023yso} to three loops. For $1$-jettiness, we consider the limit in which the jet direction $n_3$ is collinear to the incoming direction $n_1$. At the dipole's canonical scale ($\mu_{ij}^2=\frac{2 \,e^{-2\gamma_E}}{u^2 n_i\cdot n_j}$), the leading-power collinear scaling  reads
\begin{equation}\label{eq:endpoint}
\begin{split}
  \tilde s_{\TauN{1},\{1,3\}}^{(3)}&\to
   s^{(3)}_{\TauN{0}} \,,\\
  \tilde s_{\TauN{1},\{1,2\}}^{(3)}
  &\to s^{(3)}_{\TauN{0}} + \beta_0^2 A L_y^2 + (\beta_1 A + 2\beta_0 B)L_y + D_3 \,,
\end{split}
\end{equation}
where $L_y=-\ln(1+e^{2|y|})$. Coupling renormalization fixes the coefficients of both logarithms in terms of the known lower-order constants $A$ and $B$~\cite{Bell:2023yso,supplemental}. 
The constant $D_3$ is calculated numerically by first resolving the merging axes, performing an expansion by regions of the resulting phase-space integrals, and finally evaluating the corresponding contribution to the soft function with our method. 

Equation~\eqref{eq:endpoint} thus determines the leading-power behavior of the $\{12\}$ and $\{13\}$ dipoles at arbitrarily small beam-jet angles. Similar considerations apply to the limit where $n_3$ is collinear to $n_2$, in which the same leading power scaling is satisfied due to symmetry arguments.

\par\medskip\noindent\begin{minipage}{\columnwidth}
\centering
\includegraphics[width=\columnwidth]{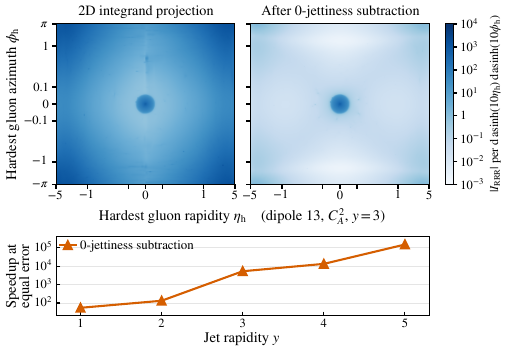}
\captionof{figure} {Upper panel: Triple-gluon integrand for the $\{13\}$ dipole coefficient of $1$-jettiness ($y=3$) as a function of the rapidity and azimuth of the hardest soft gluon in the $\{13\}$ dipole frame. Lower panel: Speed up as a function of the jet rapidity $y$ for the full $\Delta\tilde{s}^{(n)}_{\Tau}$ w.r.t.~the direct calculation at equal statistical error.}
\label{fig:efficiency}
\end{minipage}\par\medskip

We then verify that taking the same limit in the  full calculation reproduces these endpoint predictions in all collinear limits and for all four color structures contributing to the maximally non-Abelian dipole structure. This provides a stringent check that is further discussed in the supplemental material to this Letter~\cite{supplemental}.

\paragraph*{Algorithmic optimizations.—}

The numerical evaluation of the complete N$^3$LO corrections to the $N$-jettiness soft function becomes increasingly challenging with $N$. For $N+2$ hard directions, the number of dipoles grows quadratically as $(N+2)(N+1)/2$, while the $(2N-1)$-dimensional space of Wilson-line configurations renders the soft function a multidimensional quantity even after integration over the soft radiation. Moreover, the partitioning of the soft-radiation phase space into $(2N+1)$ regions further increases the complexity of the MC integration.
Since the computation of each dipole coefficient takes, on average,  a few hours per phase-space point for sub-percent precision, the computational costs rapidly becomes unbearable. 
Hence, it is important to optimize the numerical computation and we adopt two techniques to improve the performance. 

The first makes use of the knowledge of the soft function in the limit in which one of the final-state jets becomes collinear to the beam direction. It is instructive to illustrate this technique, that we dub \emph{reduced-geometry subtraction}, in the context of $1$-jettiness.
In this limit, as discussed above (c.f.~Eqs.~\eqref{eq:endpoint}), 
the contribution of the dipoles can be predicted precisely by approximating the integrand with the one in the forward limit.

It is then useful to consider the difference between the integrand in full (target) kinematics and the one in this reduced kinematics in which the jet is assumed to be collinear to the beam. The quantity $\Delta\tilde{s}^{(n)}_{\TauN{1}}$ for that dipole is then obtained by adding to this difference the approximation in Eqs.~\eqref{eq:endpoint}.
The reason why this simple trick leads to important simplifications in the calculation is that the integral of the difference between the target and reference integrands has a support that shrinks rapidly as the jet approaches the beam direction.

As an example, we can consider the $\{13\}$ dipole. The reference calculation is simply given by $\Delta\tilde{s}^{(n)}_{\TauN{0}}$~\eqref{eq:endpoint}, and the correction $\Delta\tilde{s}^{(n)}_{\TauN{1}}$ is therefore obtained as
\begin{align}
  &\Delta\tilde{s}_{\TauN{1},\,\{1,3\}}^{(3)}
  = \Delta\tilde{s}_{\TauN{0}}^{(3)} + \sum_{m=2}^{3}\int\dd\Phi_m\,{\cal M}_s^{(3-m)}
  \label{eq:reference}\\
  &\enspace\times\Bigl[w_m(n_1,n_2,n_3;\{k_m\})-w_m(n_1,n_3;\{k_m\})\Bigr]\,, \notag
\end{align}
where the reduced integrand simply amounts to removing the hard direction $n_2$ in the evaluation of the observable, that degenerates to $0$-jettiness. One then adds back $\Delta\tilde{s}_{\TauN{0}}^{(3)}$ that is known analytically~\cite{Baranowski:2024vxg,Buonocore:2026tsu}.
The change in the support of the original and subtracted integrands is displayed in the top panel of Fig.~\ref{fig:efficiency} for a sample jet rapidity $y$. The lower panel shows the typical speed up compared to the direct integration as a function of the rapidity of the jet.
Concretely, for a relatively central jet, this reduces the average run time to achieve permille precision on the dipole coefficient $\tilde{s}_{\TauN{2},\,\{1,3\}}^{(3)}$ from a few hours to minutes.

\begin{figure}[!tbp]
\centering
\includegraphics[width=\columnwidth]{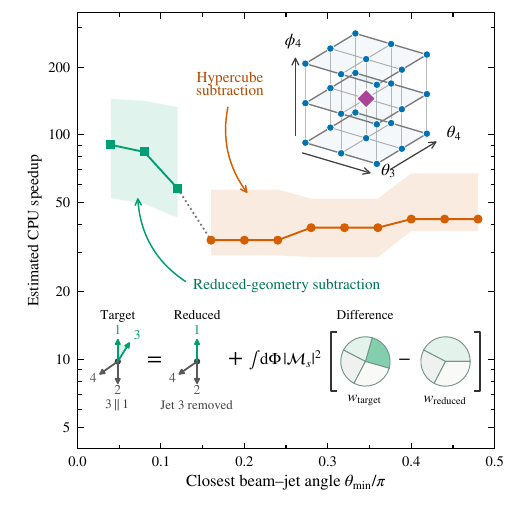}
\caption{Median CPU speed up across phase space for the beam-beam  coefficient $\tilde{s}_{\TauN{2},\,\{1,2\}}^{(3)}$ due to the combination of hypercube and reduced-geometry subtractions. The diamond marks the reference for the former.}
\label{fig:grid-insets}
\end{figure}

The second optimization technique is useful for the calculation of $N$-jettiness soft functions for $N>1$. Here, one makes use of the fact that the $N$-jettiness measurement function is a sum of minima of scalar products between hard directions and soft momenta.
When one changes some, but not all, hard directions for many values of the soft momenta, the minimum and, therefore, the measurement function, remains the same.
It follows that the integration of the difference of the soft function integrands for two neighbouring sets of hard momenta is much more efficient than the computation of either of the two separately. 

We dub this \emph{hypercube subtraction}, where one central value on a given $d$-dimensional phase-space lattice serves as the
reference for all the other $3^d-1$ surrounding points. Each target contribution to the soft function is computed as the sum of the reference and the corresponding integral of the above difference.
As an example of the impact, Fig.~\ref{fig:grid-insets} shows the average speed up due to the combination of the two optimization tricks on the computation of the $2$-jettiness beam-beam dipole coefficient $\tilde{s}_{\TauN{2},\,\{1,2\}}^{(3)}$ for $pp\to X+jj$, as a function of the angular separation between the beam and one of the jets.
The speedups achieved with these techniques reach several orders of magnitude for individual contributions and, crucially, translate into reductions in computational cost by more than one order of magnitude for complete phenomenological soft-function grids at N$^3$LO. 
More details are provided in the Supplemental Material~\cite{supplemental}.
This makes it certain that the calculation of the soft function, even for higher multiplicity final states, will not be an obstacle for N$^3$LO QCD calculations.

In evaluating the phase-space integrals with these methods, an efficient sampling must resolve the support left by the differences between measurements.
In addition, the minimum defining the $N$-jettiness measurement creates phase-space boundaries that correlate the integration variables. To resolve these, we use the BASIN (Blockwise Adaptive Sampling with Interdimensional Nesting) integration method, implemented in
\textsc{kakuhen}~\cite{BASIN}, whose conditional sampling grids adapt to these correlations. 

\begin{figure}[!t]
\centering
\includegraphics[width=\columnwidth]{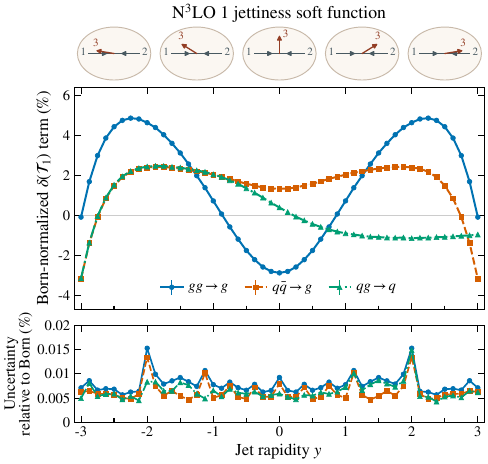}
\caption{Coefficient of $\delta(\TauN{1})$ for the $1$-jettiness soft function, normalized to the Born rate. 
The lower panel shows one standard error as a percentage of the Born rate.
Due to the large values taken by the soft function at large rapidities we show only the central rapidity region. The grid in the ancillary file ranges in $y \in [-5,5]$ beyond which one can use the leading power approximation~\eqref{eq:reference}.}
\label{fig:onejet-channels}
\end{figure}

\begin{figure}[tbp]
\centering
\includegraphics[width=\columnwidth]{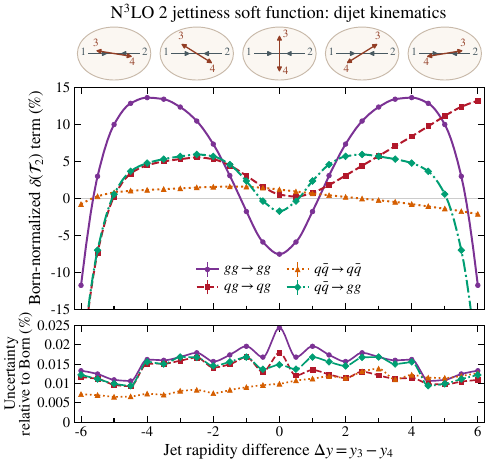}
\caption{Coefficient $\delta(\TauN{2})$ for the $2$-jettiness soft function in $pp\to jj$, as a function of the jet rapidity
difference. Normalization, parameters, and uncertainties as in
Fig.~\ref{fig:onejet-channels}}
\label{fig:dijets}
\end{figure}

\paragraph*{Results.---}
We start by presenting the three-loop dipole contribution to the $1$- and $2$-jettiness soft functions for color-singlet-plus-jet and for dijet production in
Figs.~\ref{fig:onejet-channels} and~\ref{fig:dijets}. 
The figures show the physical coefficients of $\delta(\TauN{1})$ and $\delta(\TauN{2})$, respectively, obtained by including, in addition to our calculation, all the terms predicted by non-Abelian exponentiation and performing the inverse Laplace transform of the resulting soft functions.
Throughout the text we will refer to a \emph{Born normalized} soft function as the quantity obtained by contracting the soft function with the normalized tree-level hard function $\operatorname{Tr}\!\left[\boldsymbol H^{(0)}_{\kappa}\,\boldsymbol{ S}^{(R)}_{\Tau,\kappa}\right]/\mathrm{Tr}[\boldsymbol H_\kappa^{(0)}]$. In this normalization, the coefficient of $\delta(\Tau)$ at Born level is unity.
The numerical grids shown in Figs.~\ref{fig:onejet-channels} and~\ref{fig:dijets} are Born normalized and are ready for use in phenomenological applications. We provide them as ancillary material with this Letter. 

For $1$-jettiness, the soft function depends only on the jet rapidity. Beam exchange relates the two beam-jet dipoles, while the beam-beam dipole is even in rapidity. Figure~\ref{fig:onejet-channels} shows how
these contributions combine in the partonic channels for a color singlet recoiling against a jet. The Supplemental Material~\cite{supplemental} shows results resolving each dipole by color structure and into its inclusive term and
$\Delta\tilde{s}^{(n)}_{\TauN{1}}$.

In Fig.~\ref{fig:dijets} we show results for $N=2$ for the case of two back-to-back jets in their center-of-mass frame. 
In this case the outgoing jets have opposite rapidities and therefore the soft function still depends on a single angle. 
We label the jets with indices 3 and 4 and scan their rapidity difference, $\Delta y=y_3-y_4=2y$, with the beams along the
$z$ axis. Pair-exchange symmetries reduce the six dipoles to
three independent coefficients. In both quark and gluon sub-processes the three-loop soft contribution can reach several percent of the Born rate, making it essential for percent-level predictions.

In the ancillary files and in Ref.~\cite{supplemental}, we also provide $2$-jettiness results for dijet production in association with a color singlet.
Following what was done at NNLO in Ref.~\cite{Bell:2023yso}, we provide a grid usable for phenomenological applications, in which we sample 24 values of each polar angle and 50 azimuthal angles with spacing $\pi/25$.

\begin{figure}[tbp]
\centering
\includegraphics[width=\columnwidth]{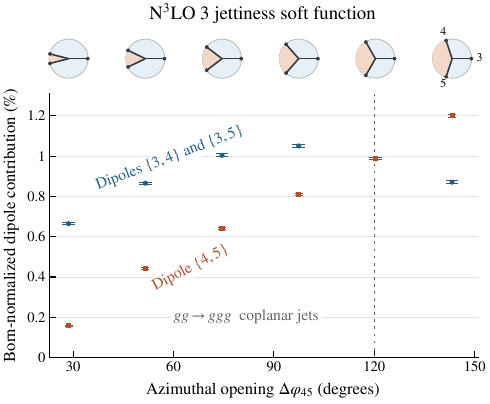}
\caption{$3$-jettiness jet-jet dipole terms at N$^3$LO $2(\alpha_s/4\pi)^3\tilde s^{(R),(3)}_{\TauN{3},\{i,j\}}\,\frac{\mathrm{Tr}[\boldsymbol H^{(0)}\boldsymbol T_i\cdot\boldsymbol T_j]}{\mathrm{Tr}[\boldsymbol H^{(0)}]}$. 
Dipoles 34 and 35 coincide by reflection symmetry. Bars represent the statistical errors, while the dashed line marks the
equiangular configuration, at which all jet-jet coefficients  coincide.}
\label{fig:three-jettiness}
\end{figure}

For $3$-jettiness, the soft function depends on 5 angles. For illustration purposes, we consider in Fig.~\ref{fig:three-jettiness} the configurations in which all three jets have zero rapidity, with jet 3 being opposite the azimuthal bisector of the $4,5$ pair for the partonic channel $gg\to ggg$ and show the Born normalized jet-jet dipole constants at $\alpha_s=0.118$ for few values of the azimuthal opening angle.

\paragraph*{Conclusions.---}
We have determined the full dipole contribution to the $N$-jettiness soft function at N$^3$LO QCD  for arbitrary jet multiplicity. This result  provides the last missing piece for computing cross sections for processes with QCD jets at hadron and lepton colliders at N$^3$LO in the leading-color approximation using $N$-jettiness slicing. 
We have presented explicit dipole coefficients for
$N=1,2,3$ at hadron colliders.
For $1$- and $2$-jettiness, the numerical grids provided in the ancillary files cover phase spaces relevant for  LHC applications and can be immediately employed in phenomenological calculations. With this calculation, we have overcome the major obstacle to fully-differential multijet predictions at N$^3$LO QCD using $N$-jettiness slicing, paving the way for related applications to collider phenomenology.

A full-color determination of the soft function also requires
higher-point color correlators (cf. Eq.~\eqref{eq:lnS}), whose kernels are less singular than the dipole kernel at the same perturbative order. This milder singular behavior suggests that our strategy can be adapted to these contributions as well, an extension we leave to future work.

\smallskip
\noindent\emph{Acknowledgments.}---KM is  partially supported by the Deutsche Forschungsgemeinschaft (DFG, German Research Foundation) under grant 396021762 - TRR 257.
The work of AP is supported by the ERC Consolidator Grant 101169614.
The work of LB, MD and PM was funded by the European Union (ERC, grant agreement No.~101044599). Views and opinions expressed are, however, those of the authors only and do not necessarily reflect those of the European Union or the European Research Council Executive Agency. Neither the European Union nor the granting authority can be held responsible for them.
We have used AI agents for code implementation and in the editing process of this manuscript.

\bibliographystyle{apsrev4-1}
\bibliography{refs}

\onecolumngrid
\raggedbottom
\allowdisplaybreaks
\setcounter{secnumdepth}{2}

\clearpage

\section*{Supplemental Material}

The calculation of the dipole terms in the $N$-jettiness soft function reported in this Letter is based on the semi-numerical approach of Refs.~\cite{Buonocore:2026yai,Buonocore:2026tsu}. Most of the computational effort lies in evaluating the finite correction $\Delta \tilde{s}^{(3)}$ in Eq.~\eqref{eq:inclusive-delta}. Its individual contributions contain soft and collinear
singularities when a single emission becomes unresolved. Similar to standard fixed-order computations, we treat these
singularities using subtraction methods, see Eq.~\eqref{eq:local-subtraction}.
Even after subtraction, the numerical integration is highly non-trivial and time-consuming but can be optimized, as explained in the main body of the Letter.

We use the observable-based subtraction (OBS) and matrix-element-based subtraction (MES) schemes introduced in Ref.~\cite{Buonocore:2026tsu}. Each subtraction scheme was implemented into a numerical code and subsequently optimized with the assistance of a large language model (LLM).
In addition, starting directly from the description in Ref.~\cite{Buonocore:2026tsu}, multiple LLM agents wrote and optimized a second, independent implementation of each subtraction scheme under human supervision. 
Because MES provides analytic expressions for the integrated subtraction, its implementations are generally more efficient than their OBS counterparts.
We therefore chose the MES code developed by the LLM agents for the
large-scale production runs that yielded the results reported in the main text and the numerical grids supplied in the ancillary files, and use of  all four independent implementations to perform cross-checks at various phase-space points.
The optimizations described in the Letter allowed us to compute the full 1-jettiness grid, resolving each color structure at 81 jet rapidities, in about 750 CPU hours. We estimate that a direct calculation at the same precision without the above optimizations would require about 20k CPU hours. We note, moreover, that this grid extends all the way to $|y|=5$, where the jet gets extremely collinear with one of the beams, and that the statistical uncertainty across the three partonic channels is about $1\cdot 10^{-4}$ of the Born rate. 
For central jets ($|y| < 3$) the same optimizations allows us to generate a grid providing the $\delta(\TauN{1})$ at 2 permille accuracy of the Born rate in a minute on a laptop.

This Supplemental material contains additional results for $1$- and $2$-jettiness.  
In particular, for $1$-jettiness, we 
\begin{itemize}
    \item present the comparison of the $1$-jettiness correction $\Delta \tilde{s}^{(3)}_{\TauN{1}}$ computed with the OBS and MES subtraction schemes; 
    \item show how to obtain and use the expansion in the forward-jet limit of a beam-beam dipole as an additional check of the calculation;
    \item give the breakdown of the soft function into different color structures and inclusive and $\Delta \tilde{s}^{(3)}_{\TauN{1}}$  contributions.
\end{itemize}
\subsection*{1-jettiness}

\begin{figure}
\includegraphics[width=.98\textwidth]{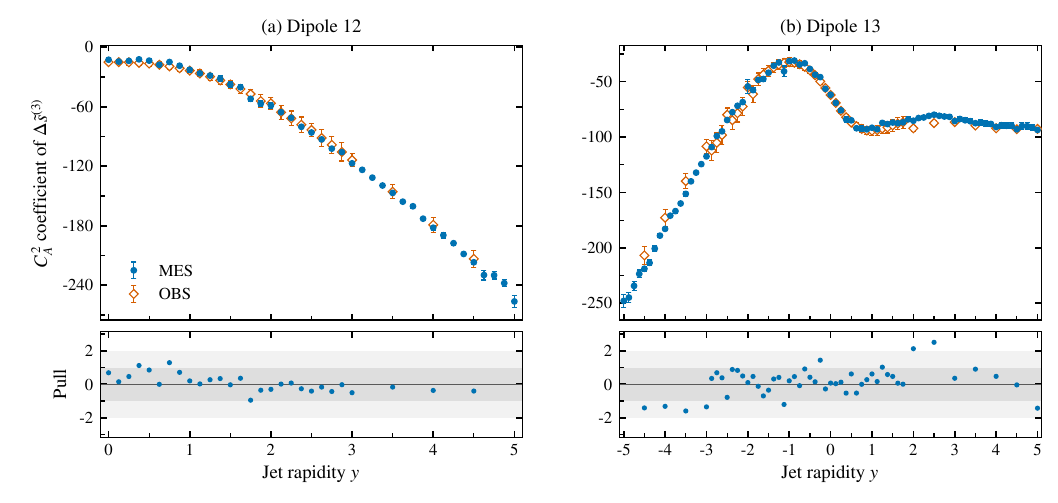}
\caption{Independent MES and OBS calculations of
the $C_A^2$ coefficient of $\Delta\tilde s^{(3)}$ for $1$-jettiness,
at each dipole's canonical scale. The coupling, $C_A^2$, and the ordered
color correlator are stripped. 
Error bars denote one standard error. 
The lower panels show the difference (MES minus OBS) in units of
its combined statistical error, with bands at one and two standard
errors.
}
\label{fig:onejet-method-validation}
\end{figure}

\paragraph{OBS versus MES validation.} We begin the discussion of the $1$-jettiness calculation with the most demanding partonic channel, in which the final state contains three gluons.
In Figure~\ref{fig:onejet-method-validation}, we compare the independent MES and OBS evaluations of the $\Delta {\tilde s}^{(3)}$ term in the soft function for two inequivalent dipoles, beam-beam and beam-jet.
We compare these contributions directly because adding to them 
the inclusive contribution could hide a relative discrepancy between the two evaluations.
The two methods agree well across the displayed rapidity range, including the forward region. Swapping the two beam directions determines the remaining beam-jet dipole and the beam-beam coefficient at negative rapidity.

\paragraph{The beam-beam dipole at large rapidity.} Expanding the forward-jet in the collinear limit helps the computational setup in two ways.
It provides an independent check of the three-loop calculation, and it guides the choice of a reference measurement for reducing the variance at finite rapidity.

Consider the beam-beam dipole at its canonical renormalization scale as the direction of jet (3) approaches the direction of beam 1. Denoting the relative angle between $\vec n_1$ and $\vec n_3$ as $\theta_{13}$, we introduce a parameter
$\delta=\sin^2(\theta_{13}/2)$ which vanishes in the limit 
$\theta_{13} \to 0$. We also use the notation
$L_y=\ln\delta=-\ln(1+e^{2|y|})$, with $y$ being the jet rapidity.

The expansion through NNLO in Ref.~\cite{Bell:2023yso}
identified two angular regions. At fixed emission angles,
the beam and jet axes coincide in the collinear limit, so that the $1$-jettiness measurement reduces to $0$-jettiness. Radiation
at angles of order $\sqrt{\delta}$ relative to first beam resolves the two axes even as their
separation vanishes. The collinear singularity of the beam-beam dipole
compensates for the shrinking solid angle, leaving a finite offset $A$ at one
loop and a correction $\beta_0 A L_y+B$ at two loops, with~\cite{Bell:2023yso}
\begin{equation}
 A=-\frac{\pi^2}{3},\qquad B=-8.023(2)\,C_A+10.0335(2)\,T_F n_f .
\end{equation}

To evaluate the collinear contribution at three loops, we orient the transverse $x$
axis along the jet direction and write the beam projections of each momentum $p$ as
$n_1\cdot p=\sqrt{\delta}\,k^+$ and $n_2\cdot p=k^-/\sqrt{\delta}$.
Keeping $k^\pm$ and $k_\perp=p_\perp$ fixed allows either the beam or the jet to
set the measurement as $\delta\to0$. After removing their common factor
$\sqrt{\delta}$, we obtain $k^+$ for $0$-jettiness and
$t(k)=\min(k^+,k^++k^--2k_x)$ for $1$-jettiness.
For $K_{\rm tot}=\sum_a k_a$, the collinear correction to the bare order-$n$
coefficient is $\delta^{n\epsilon}F_n(\epsilon)$ in $d=4-2\epsilon$.
We note that the prefactor carries the full dependence on the opening angle at
leading power, so the integrals defining $F_n$ need to be evaluated only once.
The inclusive and delta contributions to $F_n=F_n^{\rm inc}+F_n^\Delta$ are
\begin{align}
 F_n^{\rm inc}(\epsilon)
 &=\int\dd^d K_{\rm tot}\,s_{\mathrm{F.D.}}^{(n)}(K_{\rm tot})
       \bigl(e^{-u t(K_{\rm tot})}-e^{-u K_{\rm tot}^+}\bigr),\notag\\
 F_n^\Delta(\epsilon)
 &=\sum_{m=2}^n\int\dd\Phi_m\,{\cal M}_{s,m}^{(n-m)}
       \bigl(e^{-u\sum_a t(k_a)}-e^{-u t(K_{\rm tot})}\bigr) \,,
 \label{eq:supp-region-integrals}
\end{align}
and we note that $F_1^\Delta=0$.
In the first integral, the measurement acts on the total momentum $K_{\rm tot}$,
with its invariant mass retained in the fully differential soft function.
The second integral resolves the individual emissions.
The limiting $0$-jettiness measurement is additive in $k^+$,
so its exact and inclusive weights coincide in this region. At three loops,
the delta receives contributions from the tree-level triple-soft and one-loop double-soft
currents. We combine them using the single-unresolved subtraction described
above, applying the same limiting measurement to the counterterms.
The powers $\delta^{n\epsilon}$ generate rapidity logarithms when the
bare coefficients are combined with the renormalization counterterms.
The renormzalized three-loop coefficient reads
\begin{equation}
 \delta^{3\epsilon}F_3
 -\frac{2\beta_0}{\epsilon}\,\delta^{2\epsilon}F_2
 +\left(\frac{\beta_0^2}{\epsilon^2}-\frac{\beta_1}{2\epsilon}\right)
   \delta^\epsilon F_1 \,.
\end{equation}
Writing $F_{n,k}$ for the coefficient of $\epsilon^k$ in $F_n$, we obtain
the constant term in $L_y$,
\begin{equation}\label{eq:endpoint-integral}
 D_3=F_{3,0}-2\beta_0 F_{2,1}+\beta_0^2 F_{1,2}-\frac{1}{2}\beta_1 F_{1,1}.
\end{equation}
This relation applies separately to the inclusive and delta contributions in Eq.~\eqref{eq:supp-region-integrals}. Since $F_1^\Delta=0$, the double logarithm stems entirely from
the inclusive coefficient. Suppressing the common dipole labels and
displaying the wide-angle $0$-jettiness contribution explicitly, we find
\begin{align}
 \tilde s_{\TauN{1}^{\rm inc}}^{(3)}-\tilde s_{\TauN{0}^{\rm inc}}^{(3)}
 &=\beta_0^2 A L_y^2+(\beta_1 A+2\beta_0 B_{\rm inc})L_y+D_3^{\rm inc} + \mathcal{O}\left(  z^0 \right) ,\notag\\
 \Delta\tilde s_{\TauN{1}}^{(3)}-\Delta\tilde s_{\TauN{0}}^{(3)}
 &=2\beta_0 B_\Delta L_y+D_3^\Delta + \mathcal{O}\left(  z^0 \right) \,,
 \label{eq:supp-endpoint}
\end{align}
where we neglected power corrections in $z= 1/|y| \to 0$. Integrating the two-loop inclusive measurement against the fully
differential kernel gives
\begin{equation}
 B_{\rm inc}=C_A\!\left(27\zeta_4-\frac{44}{3}\zeta_3-\frac{134}{9}\zeta_2\right)
       +T_F n_f\!\left(\frac{16}{3}\zeta_3+\frac{40}{9}\zeta_2\right) \,,
\end{equation}
and therefore $B_\Delta=B-B_{\rm inc}=4.876(2)\,C_A-3.6883(2)\,T_F n_f$.
Coupling renormalization of this offset produces the single logarithm
at three loops. In the $C_F T_F n_f$ contribution, also this logarithm vanishes,
so the difference between the $1$- and $0$-jettiness $\Delta$-contributions at large $|y|$ directly tests $D_3^\Delta$.

\begin{figure}
\includegraphics[width=.89\textwidth]{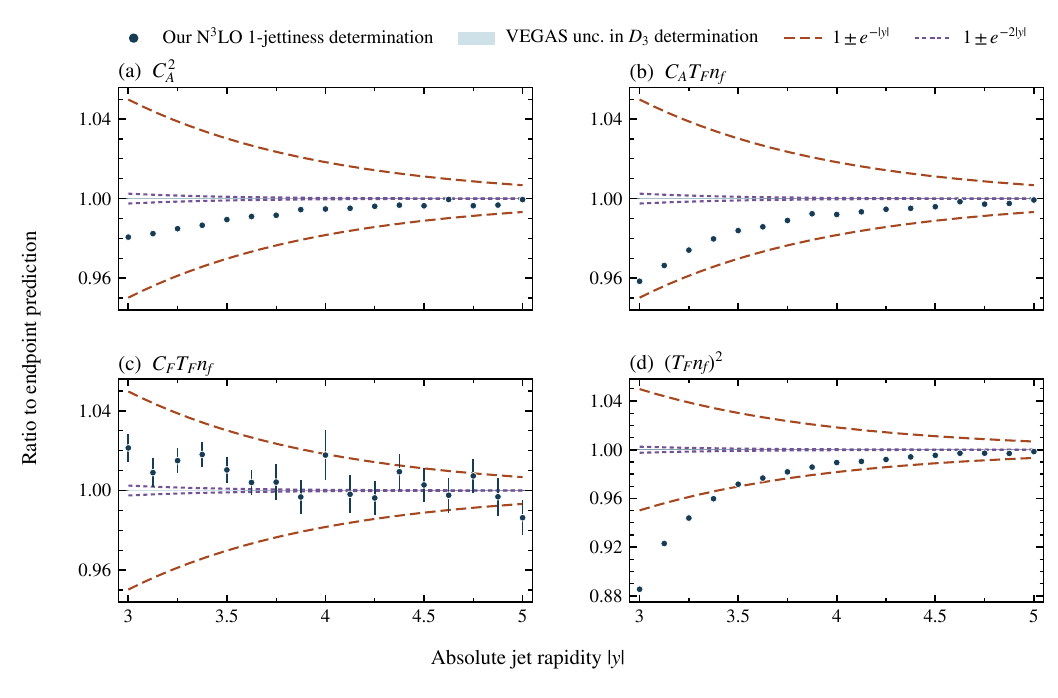}\par
\caption{Three-loop beam-beam dipole for $1$-jettiness at
large jet rapidity. Each panel shows the ratio of the directly
computed coefficient to its leading-power prediction for one of the
four color structures. The error bars indicate the statistical
uncertainty of the direct calculation. The shaded band reflects the
uncertainties in $D_3$ and the coefficient of $L_y$ in the leading-power
prediction. To illustrate the size and rapidity dependence of
departures from unity ratio, we show linear (dashed red) and quadratic
(dotted black) power corrections, each with unit coefficient.}
\label{fig:onejet-endpoint-validation}
\end{figure}

We determine the two contributions to $D_3$ listed in Table~\ref{tab:endpoint-constants}
by Monte Carlo integration using the limiting
measurement functions. For the inclusive term, we extract the coefficient of $L_y^0$ from the fully differential kernel, keeping the plus distributions in the invariant mass of $K$.
For the $\delta$ contribution, we integrate the subtracted RRR and RRV
contributions with the limiting measurement functions of Eq.~\eqref{eq:supp-region-integrals}.
Adding the collinear terms of Eq.~\eqref{eq:supp-endpoint} to the
wide-angle contribution gives the leading-power prediction for the full
beam-beam coefficient at arbitrarily small beam-jet angles.
In Figure~\ref{fig:onejet-endpoint-validation}, we show the comparison of this prediction to the direct calculation at finite rapidity. We observe that at large $|y|$ the coefficient of all four colour structures approach the expected asymptotic behaviour. The scaling of the deviation from the leading power behaviour at finite rapidity is compatible with that of a linear power correction, shown in the plot as dashed red curve assuming a unit coefficient.  

\begin{table}
\begin{tabular}{lrrr}
\hline\hline
Color structure & $D_3^{\rm inc}$  & $D_3^\Delta$ & $D_3$\\
\hline
$C_A^2$       & $-1012.51$ & $201.128\pm0.161$    & $-811.379\pm0.161$\\
$C_A T_F n_f$ & $622.843$ & $-127.717\pm0.053$   & $495.126\pm0.053$\\
$C_F T_F n_f$ & 16.273 & $-3.801\pm0.016$     & $12.472\pm0.016$\\
$(T_F n_f)^2$ & $-114.008$ & $23.1172\pm0.0005$   & $-90.8910\pm0.0005$\\
\hline\hline
\end{tabular}
\caption{Collinear contributions to the three-loop beam-beam
constant, split by color. Uncertainties are statistical.}
\label{tab:endpoint-constants}
\end{table}

\subsubsection*{Dipole coefficients}

\begin{figure}
\includegraphics[width=.98\textwidth]{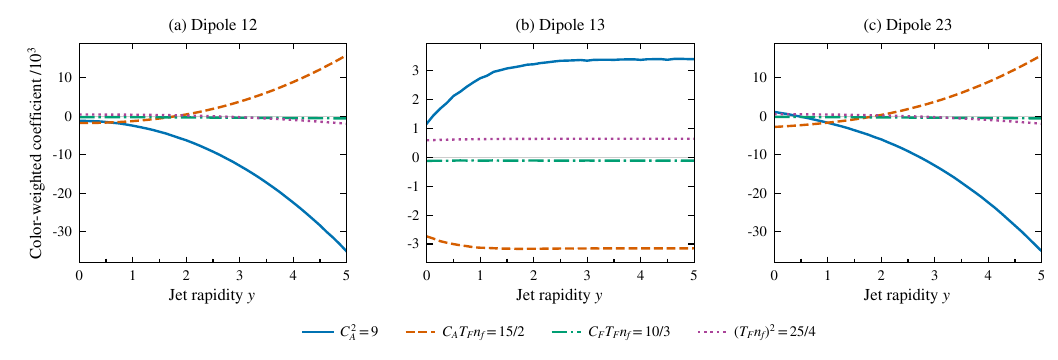}
\caption{One-jettiness three-loop soft function dipole coefficients, including both
the inclusive contribution and delta, evaluated at each dipole's canonical scale.
The three panels show dipoles 12, 13, and 23. Each curve includes the
numerical color factor indicated in the legend, for $C_A=3$, $C_F=4/3$,
$T_F=1/2$, and five light flavors; the coupling and the colour correlator $T_i\cdot T_j$ are stripped.
}
\label{fig:onejet}
\end{figure}

In this section, we present additional plots of the $1$-jettiness soft
function. For each of the three dipoles $12$, $13$, and $23$,
Figure~\ref{fig:onejet} shows the decomposition into colour structures, including both the inclusive and delta contributions.

\begin{figure}
\includegraphics[width=.98\textwidth]{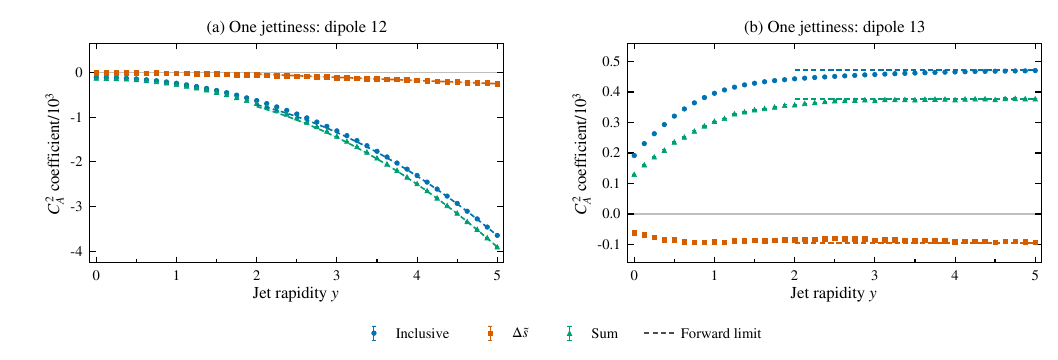}
\caption{Inclusive, delta, and total 1-jettiness soft function coefficients
for dipoles 12 and 13 at their canonical scales in the $ggg$ final state, with the coupling,
$C_A^2$, and the color correlator $T_i\cdot T_j$ stripped. Every marker is a
calculated point, with its statistical error bar. Dashed curves show the forward asymptotic predictions.}
\label{fig:onejet-limits}
\end{figure}

Figure~\ref{fig:onejet-limits} shows the inclusive and delta
contributions to the $C_A^2$ colour structure separately for the
independent dipole coefficients $12$ and $13$. For each dipole, we also
show the sum of these contributions and compare it with its asymptotic
behaviour in the forward limit. The beam--jet coefficient $13$ approaches
its $0$-jettiness value, and the beam--beam coefficient $12$ develops
logarithms in $L_y$ and $L_y^2$, see eq.~\eqref{eq:supp-endpoint}.

\vspace{12pt}

\subsection*{Additional results for $2$-jettiness}

For the case of $pp\to X+jj$ production, we have computed a grid of 172,656 dipole entries, determined from 23,040 independent calculations
using beam exchange, jet exchange, and azimuthal symmetries. 
Each entry includes both the inclusive contribution and $\Delta \tilde{s}^{(3)}$, summed over the dipole color structures and number of light flavors set to five. The full grid is provided as an ancillary file.
Using the optimizations outlined in the Letter, as well as symmetry relations, we obtain all the corresponding 172,656 dipole coefficients with a median relative statistical uncertainty on the N$^3$LO dipole contribution itself below $1\%$ in about 11,350 CPU hours, corresponding to an average of 25 minutes per independent dipole.\footnote{For back-to-back jets, we obtained the full 2-jettiness grid provided in the ancillary files, resolving all four color structures at 25 values of $\Delta y$, in about 150 CPU hours. The grid extends to rapidity separations as large as $|\Delta y|=6$, yet the median statistical uncertainty across the eight partonic channels is about 0.01\% of the Born rate. With a target uncertainty of two per mille of the Born rate, we can generate all eight channels on the same grid in just ten minutes on four CPU cores.}

\begin{figure}
\includegraphics[width=\textwidth]{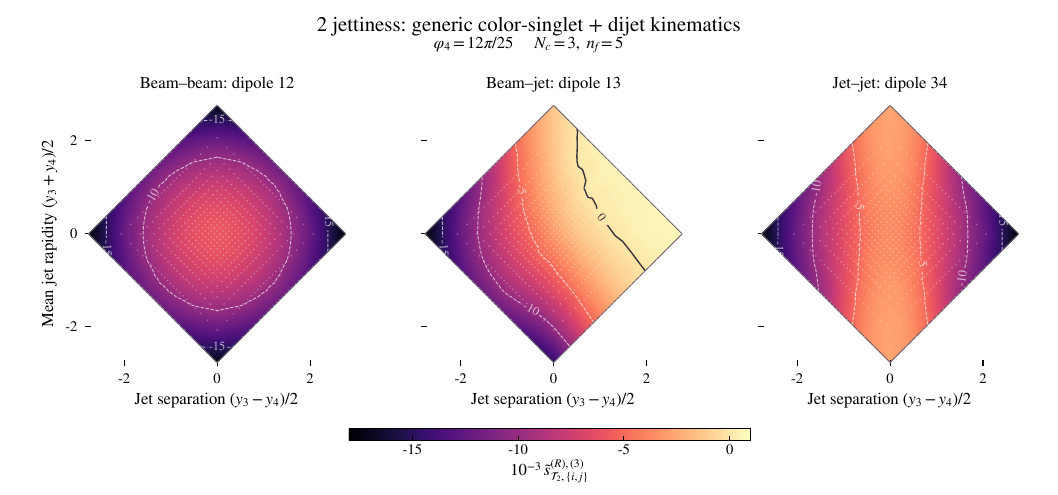}
\caption{ Dipole contributions to the $2$-jettiness soft function at relative jet azimuth
$\varphi_4=12\pi/25$, displayed against half the jets rapidity difference and the mean jet rapidity. The three panels show the connected three-loop coefficients for dipoles $\{12\}$, $\{13\}$, and $\{34\}$, for $N_c=3$ and $n_f=5$. For each dipole, the coupling and $\boldsymbol T_i\cdot\boldsymbol T_j$ factor are stripped, and we set $\mu$ to the corresponding dipole canonical scale. The common color scale and contour labels are in units
of $10^3$. Dots mark all 576 calculated geometries in each panel, and
contours linearly connect the sampled values. The diamond-shaped domain is the image of the angular lattice in the coordinates shown. 
}
\label{fig:twojet-generic}
\end{figure}

For this class of processes, the phase space can be parametrized in terms of the rapidities of the two jets, $y_3$ and $y_4$ and the relative azimuth between the two, $\varphi_4$. 
To visualize the results, in Figure~\ref{fig:twojet-generic}, we show two-dimensional heat map at fixed relative azimuth $\varphi = 12 \pi /25$ as function of half the rapidity difference $(y_3-y_4)/2$ and the mean rapidity $(y_3+y_4)/2$.

\end{document}